\documentclass[aps,prl,twocolumn,superscriptaddress,nofootinbib,nobibnotes,amsmath,amssymb,floatfix]{revtex4-2}
\usepackage{bm,graphicx,xcolor,mathtools}
\graphicspath{{figs/}}
\usepackage[colorlinks=true,linkcolor=black,citecolor=black,urlcolor=black]{hyperref}
\usepackage{cancel}
\usepackage{soul}
\usepackage[authormarkup=none, commentmarkup=uwave]{changes}
\definechangesauthor[color=teal]{CK} 
\definechangesauthor[color=blue]{RP}
\definechangesauthor[color=purple]{nonhocapito}% e.g. \added[id=CK]{text text}
\definechangesauthor[color=orange]{PB}
\definechangesauthor[color=red]{PR}
\definechangesauthor[color=magenta]{MG}

\newcommand{\T}{\top}
\newcommand{\one}{\mathbb{I}}
\newcommand{\E}[1]{\langle #1\rangle}
\newcommand{\N}{\mathcal N}
\newcommand{\R}{\mathbb R}
\newcommand{\fb}{\bar f}
\newcommand{\Rm}{\mathsf{R}}
\newcommand{\Mm}{\mathsf{M}}
\newcommand{\tr}{\operatorname{tr}}

\begin{document}

\title{Two-Fluid Kernel Renormalization: Condensation of Hidden Units in Bayesian Neural Networks}

\author{P. Baglioni}
\affiliation{Dipartimento di Scienze Matematiche, Fisiche e Informatiche, Universit\`a di Parma, and INFN, Gruppo Collegato di Parma, Italy}
\affiliation{Operations Research and Financial Engineering, Princeton University, Princeton, NJ, USA}
\author{A. Corti}
\affiliation{Università degli Studi di Milano, and INFN sezione di Milano, Italy}
\author{M. Gherardi}
\affiliation{Università degli Studi di Milano, and INFN sezione di Milano, Italy}
\author{A. Ingrosso}
\affiliation{Donders Centre for Neuroscience, Radboud University, Nijmegen, The Netherlands}
\author{C. Keup}
\affiliation{Dipartimento di Scienze Matematiche, Fisiche e Informatiche, Universit\`a di Parma, and INFN, Gruppo Collegato di Parma, Italy}
\author{R. Pacelli}
\affiliation{Université Paris-Saclay, CNRS, LPTMS, Orsay, France}
\author{P. Rotondo}
\thanks{Authors are listed in alphabetical order.}
\affiliation{Dipartimento di Scienze Matematiche, Fisiche e Informatiche, Universit\`a di Parma, and INFN, Gruppo Collegato di Parma, Italy}
\date{\today}

\begin{abstract}
Different scaling limits of large neural networks lead to different statistical-physics descriptions of feature learning. For Bayesian single-output one-hidden-layer networks in the proportional regime, where the number of examples and the width are comparable, kernel renormalization (KR) describes learning through a single scalar order parameter that multiplies the infinite-width kernel.
 Sampling the posterior on binary image-classification tasks, we find that KR holds up to a data-dependent load, beyond which a few hidden units condense and deplete the renormalization of the remaining bulk. We show that the partition function decomposes exactly into sectors with different numbers of condensed units; solving each sector within an approximate scheme yields a two-fluid KR that predicts test loss and depletion at fixed data. For multi-index teachers on Gaussian inputs, the average over the data gives a cascade of first-order transitions, in quantitative agreement with posterior sampling.
\end{abstract}

\maketitle
%{\renewcommand\thefootnote{}\footnotetext{Authors are listed in alphabetical order.}\addtocounter{footnote}{-1}}

%=====================================================================
How neural networks learn data-dependent representations beyond the kernel regime of wide networks~\cite{neal,mackay_gp,lee_nngp,jacot,chizat_lazy}, and when this matters for generalization, is a problem at the interface of statistical physics and machine learning~\cite{engel,gabrie_review,helias_notes}. For Bayesian networks at fixed data, two descriptions coexist. Kernel renormalization (KR) states that, in the proportional limit, where the number of examples $P$ and the width $N$ diverge at fixed load $\alpha=P/N$, the predictor of a one-hidden-layer network with a scalar output is a Gaussian process 
whose kernel is the infinite-width NNGP kernel~\cite{neal,williams,lee_nngp,matthews} multiplied by a scalar order parameter $Q$~\cite{li,pacelli}. In this description, all hidden units remain statistically equivalent to prior units~\cite{corti_signatures}, forming a single Gaussian-equivalent bulk. KR predicts generalization on real data at moderate load~\cite{baglioni_prl} and extends to deep, convolutional and attention-based networks~\cite{baglioni2024,pacelli2024GP,aiudi, baglioni_wishart,bassetti,tiberi} and to transfer and continual learning~\cite{ingrosso,shan_continual}. 

Adaptive-kernel theories instead allow the shape of the kernel to change, with a number of order parameters that grows with the training set~\cite{naveh,seroussi,fischer,lauditi,andreis_ldp}; in teacher-student settings, they show that a scalar renormalization misses the learning of nonlinear target components~\cite{rubin_multiscale}. In mean-field scaling, where the output of the network is scaled by $1/N$ instead of the standard $1/\sqrt N$, the posterior can undergo a first-order transition to a mixture of Gaussian and specialized neurons~\cite{rubin_grok}. As noted in Ref.~\cite{rubin_grok}, this differs markedly from the scalar renormalization of KR, possibly because of the different scaling, and the relation between the two was left open. In mean-field scaling, it was also shown that nonlinear activations lead the posterior to organize into coding schemes, which take the form of a few outlier units for ReLU activations~\cite{vanmeegen}, and whose effect on generalization is mainly a reduction in predictor variance.

Theories that average over a generative model of the data give sharp phase diagrams, from the specialization transitions of committee machines~\cite{schwarze,saad,aubin,afanah} to Bayes-optimal extensive-width networks~\cite{cui,maillard,barbier_prx}. There, at $P\propto N_0$, with $N_0$ the input dimension, a matched student reaches the performance of the optimal linear model~\cite{cui,camilli}, and the specialization of hidden units requires $P\propto N_0^2$~\cite{barbier_prx}. To our knowledge, a closed data-averaged theory of a fully trained wide network in standard scaling, for a student that does not match the teacher, that captures both KR and the specialization of hidden units is missing.

\begin{figure}[t]
\centering\includegraphics[width=\columnwidth]{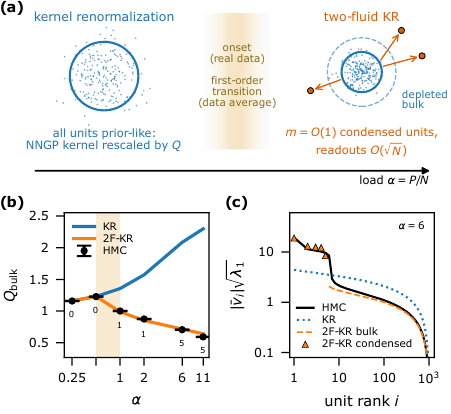}
\caption{\textbf{Two-fluid picture}. (a) Below the onset (real data) or the first-order transition (data average) all hidden units are prior-like and renormalize the NNGP kernel by a scalar $Q$ (KR). Above it, $m^*=O(1)$ units condense, with readouts $O(\sqrt N)$, and the renormalization of the remaining bulk is depleted. (b) Bulk renormalization against the load for MNIST 4 vs 9 with erf activation, $N=1000$ and $T=0.05$. KR (blue line) predicts $Q$ to grow with the load, while 2F-KR (orange line) and sampling results (black dots, HMC) show that it decreases once units condense. The number of condensed units $m^*$ selected by 2F-KR is displayed at each load. The shaded band marks the region at which the first unit condenses. (c) Sorted conditional readout means $|\bar v_i|$, at $\alpha=6$. The HMC readouts (black line, median over samples at each rank) include a few strong units, well separated from the rest by a gap, of similar size to the $m^*=5$ condensed units of 2F-KR (orange triangles). The remaining readouts follow the bulk predicted by 2F-KR (orange dashed line)~\cite[Sec.~S3.3]{SM}, while KR (blue dotted line) overestimates it.}
\label{fig:picture}
\end{figure}

\begin{figure*}[t]
\centering\includegraphics[width=\textwidth]{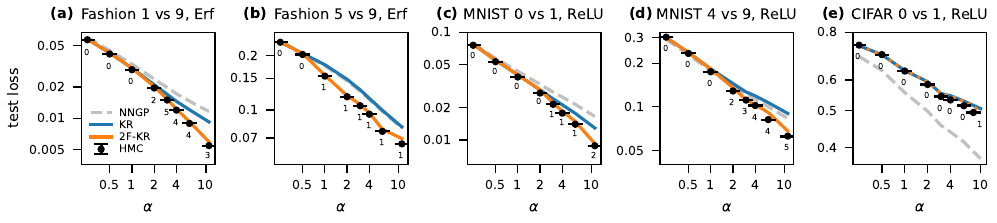}
\caption{\textbf{Bayesian test loss against the load $\alpha=P/N$ on real data}, for a network with $N=1000$ hidden units at $T=0.05$ and $\lambda_0=\lambda_1=1$. We compare the NNGP limit (grey dashed lines), KR (blue lines) and 2F-KR with the approximate Gaussian closure (orange lines, dotted in (e)) with HMC sampling of the full network (black dots). The number $m^*$ of condensed units selected by 2F-KR is also displayed at each load. Panels (a) and (b) show Fashion-MNIST 1 vs 9 and 5 vs 9 with erf activation, panels (c) and (d) MNIST 0 vs 1 and 4 vs 9 with ReLU ($N_0=784$). Panel (e) shows CIFAR-10 cars vs.\ planes with ReLU and $N_0=3072$ (the theory extends to all $10^4$ available examples at $\alpha=10$).}
\label{fig:lc}
\end{figure*}

\begin{figure}
\includegraphics[width=\columnwidth]{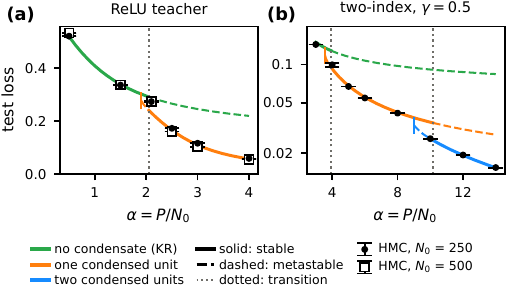}
\caption{\label{fig:3}
\textbf{Condensation transitions in a wide network} 
with $N=N_0$ hidden units, trained on
$P=\alpha N_0$ examples at $T=0.05$, $\lambda_0=\lambda_1=1$, with Gaussian inputs.
(a) Single-index teacher $y=\mathrm{relu}(\Theta_1^\top x)-1/\sqrt{2\pi}$  and ReLU student.
(b) Two-index teacher $y=\mathrm{erf}(\Theta_1^\top x)+\gamma\,\mathrm{erf}(\Theta_2^\top x)$ with $\gamma=0.5$, erf student.
HMC estimates of the test loss (markers, means over the last $10^4$ epochs) against replica theory for KR
(green line, zero condensed units), and one (orange) and two condensed units (blue). A branch is solid where it
has the largest free entropy (stable) and dashed where another branch has a larger one (metastable).
Vertical dotted lines mark the transitions. Error bars are within the markers.}
\end{figure}

In this Letter, we show that KR and adaptation coexist as two components within a single theory.
(i) On binary MNIST, Fashion-MNIST and CIFAR-10 tasks, KR predicts the test loss of posterior sampling up to a data-dependent load, beyond which a finite number of hidden units \emph{condense}: they leave the KR bulk by developing readouts $O(\sqrt N)$, far outside their prior width (Fig.~\ref{fig:picture}). (ii) The rest of the layer is still a renormalized kernel, but its renormalization is depleted: KR predicts $Q$ to grow with the load in Fig.~\ref{fig:picture}, while in the posterior it decreases. Treating the bulk with KR and the condensate explicitly gives a two-fluid kernel renormalization (2F-KR), which, evaluated with an approximate Gaussian closure, predicts the test loss, the depletion and the readouts of both fluids (Figs.~\ref{fig:picture} and~\ref{fig:lc}). (iii) For multi-index teachers on Gaussian inputs, KR reduces the bulk to a single linear unit, so that each sector becomes a low-dimensional generalized linear model and the average over the data can be carried out. Condensation occurs through a cascade of first-order transitions, and the replica theory agrees with posterior sampling across them (Fig.~\ref{fig:3}).

%=====================================================================

\paragraph*{Two-fluid decomposition.}
We consider a one-hidden-layer network $f(x)=N^{-1/2}\sum_iv_i\,\sigma(w_i\cdot x/\sqrt{N_0})$ with Gaussian priors $w_i\sim\N(0,\one/\lambda_0)$ and $v_i\sim\N(0,1/\lambda_1)$, and the posterior over the parameters $\theta=\{W,v\}$, $p(\theta|\mathcal D)\propto e^{-\frac1{2T}\sum_\mu(y^\mu-f(x^\mu))^2}\times\mu_0(\theta)$ on $P$ examples $x^\mu\in\R^{N_0}$, with $\mu_0$ the Gaussian prior above. Integrating out the readouts and introducing an auxiliary field $\fb\in\R^P$ conjugate to the network outputs on the training set, the partition function factorizes over the hidden units~\cite{pacelli}. Splitting the single-unit weight space into a condensed basin $\mathcal C$ and its complement, the binomial theorem gives exactly
\begin{equation}
Z=\sum_{m=0}^N\binom Nm\,Z_m,
\label{eq:sectors}
\end{equation}
where in $Z_m$ a given set of $m$ units lies in $\mathcal C$~\cite[Sec.~S2]{SM}; we call $Z_m$ the sector with $m$ condensed units. The decomposition holds for any choice of $\mathcal C$, and layer by layer for networks of any depth~\cite[Sec.~S2]{SM}. The two fluids enter as follows: the $N-m$ units outside $\mathcal C$ are treated as a Gaussian-equivalent population, i.e.\ by KR~\cite{baglioni_wishart}, while the $m$ condensed units keep their nonlinearity.

Let $\phi_w\in\R^P$, with components $\phi_w^\mu=\sigma(w\cdot x^\mu/\sqrt{N_0})$, be the output pattern of a unit with weights $w$ on the training set, $\mu_0(w)$ the single-unit prior and $K$ the NNGP kernel. KR treats the empirical kernel of the units as a Wishart matrix with mean $K$~\cite{baglioni_wishart}, and the partition function is dominated by the saddle-point of the KR action~\cite{li,pacelli,baglioni_prl}
\begin{equation}
S_{\rm KR}(Q)=Q-\log Q+\tfrac1N\big[\log\det A+y^\T A^{-1}y\big],
\label{eq:SKR}
\end{equation}
with $A=T\one+QK/\lambda_1$. The order parameter $Q=\lambda_1\E{|v|^2}/N$, the squared norm of the readouts, rescales the NNGP kernel. When only $n$ units are treated by KR, $S^{(n)}_{\rm KR}$ denotes the same action with $\log Q$ multiplied by $n/N$.

The KR assumption fails for atypical units. The $\fb$ integral is still Gaussian and gives~\cite[Sec.~S2]{SM}
\begin{gather}
Z_m\propto\int dQ\;e^{-\frac N2S^{(N-m)}_{\rm KR}(Q)}\,\mathcal Z_m(Q),\nonumber\\
\mathcal Z_m=\int_{{\mathcal C}^m}\prod_{c=1}^md\mu_0(w_c)\,e^{R_m},\nonumber\\
R_m=\tfrac12\,b^\T(\one+M)^{-1}b-\tfrac12\log\det(\one+M),
\label{eq:Rm}
\end{gather}
with $\phi_c\equiv\phi_{w_c}$, $b_c=\phi_c^\T A^{-1}y/\sqrt{\lambda_1N}$ and $M_{cd}=\phi_c^\T A^{-1}\phi_d/(\lambda_1N)$. $\mathcal Z_m$ is the partition function of the condensate: the Bayesian evidence of a \emph{narrow} network of $m$ units fitting the labels on top of the KR Gaussian process. The condensate sees the bulk only through the metric $A^{-1}$ and the residual $A^{-1}y=(y-f_{\rm bulk})/T$, with $f_{\rm bulk}$ the mean predictor of the bulk on the training set: the training errors of the bulk act as effective labels for the condensed units.

For a single unit, $R_1(w)$ is the reward of the unit: the increase in free entropy obtained by adding a unit with output pattern $\phi_w$ on top of the KR Gaussian process. It grows with the overlap $b$ between $\phi_w$ and the training errors of the bulk. A typical unit has $R_1=O(1)$; a unit aligned with these errors reaches $R_1=O(N)$, with a readout $O(\sqrt N)$, but pays an entropic cost: under the prior, the probability that a unit is aligned by chance is $e^{-O(N_0)}$. Concentrating the alignment on a single unit, rather than sharing it among many, is advantageous when the reward increases nonlinearly with the unit's alignment; since this energetic reward grows with $P$ while the entropic cost does not, condensation then sets in at large load.
Interestingly, hidden unit condensation is therefore related to the single-big-jump governing large deviations of sums of light-tailed random variables in the presence of nonlinear constraints~\cite{SzavitsNossan2014,Evans2005,VBB2019}, a connection we will expand upon in an upcoming work.%

Nonlinearity is essential: if the output patterns $\phi_w$ were Gaussian, as for linear units, each single unit would contribute to the partition function exactly as a bulk unit, and the sectors would recombine exactly into KR, consistent with the exactness of KR for linear networks~\cite{li,hanin_zlokapa,bassetti}. A condensate requires the non-Gaussian tails of a nonlinear activation, which make rare, strongly aligned units much more likely than for a Gaussian unit. A posterior organized around a few strong units was also found in mean-field networks in Ref.~\cite{vanmeegen}, where ReLU classifiers develop outlier units. Condensation can be seen as a counterpart in standard scaling, where the condensed units are sparse for any nonlinear activation, coexist with a bulk described by KR, and lower both the training and the test loss.

Each sector is evaluated at its own saddle point $Q_m$, where the condensate adds $-\frac2N\partial_Q\log\mathcal Z_m>0$ to the KR equation for $1/Q$, thus decreasing $Q$: the condensate depletes the bulk. The number of condensed units, or occupation, $m^*$, maximizes the sector free entropy $F(m)=\log\binom Nm+\mathcal E_m^*-\mathcal E_0^*$, with $\mathcal E_m^*$ the saddle-point exponent of $Z_m$; the binomial counts the equivalent choices of the condensed units, a permutation symmetry that each chain of posterior sampling (HMC) breaks spontaneously. We compute the test predictor from the Gaussian process whose kernel is the rescaled NNGP kernel plus a rank-$m$ contribution of the condensed units, $Q_mK/\lambda_1+(\lambda_1N)^{-1}\sum_c\phi_c\phi_c^\T$.

%=====================================================================
\paragraph*{Real data.}
On real data we evaluate $\mathcal Z_m$ with an approximate Gaussian closure: the weights of each condensed unit are taken to be Gaussian, centered on the joint maximum of $R_m-\frac{\lambda_0}2|W|^2$, with covariance given by the curvature of $R_m$ at that point. We add condensed units one at a time. For each number $m$ of condensed units, the bulk renormalization $Q_m$ is adjusted self-consistently to the presence of the condensate. The occupation $m^*$ is then the value of $m$ that maximizes the sector free entropy $F(m)$. In this way the basin $\mathcal C$ is determined by the procedure rather than fixed in advance~\cite[Sec.~S3]{SM}.

Fig.~\ref{fig:picture} tests this picture on posterior samples obtained by Hamiltonian Monte Carlo (HMC)~\cite[Sec.~S1]{SM}, for MNIST 4 vs 9 with erf activation. Given $W$, the readouts are Gaussian with means $\bar v_i$ that we compute exactly. We identify the atypical, condensed units by a gap in the sorted $|\bar v_i|$~\cite[Sec.~S1]{SM}. The remaining units give the empirical bulk renormalization $Q_{\rm bulk}=\lambda_1\E{v_i^2}_{\rm bulk}$, the mean squared readout of the bulk. KR predicts $Q$ to grow with the load on this task, whereas in HMC it decreases once units condense [Fig.~\ref{fig:picture}(b)]: the condensed units carry part of the signal and the bulk is depleted, as 2F-KR predicts. Panel (c) shows the same effect unit by unit, with a few strong readouts, of the size predicted by 2F-KR, on top of a Gaussian bulk with the depleted $Q$~\cite[Sec.~S3.3]{SM}. Because the closure is approximate, 2F-KR slightly underestimates the number of condensed units (five, against about six in HMC at $\alpha=6$), concentrating the condensate on fewer, stronger units.

Fig.~\ref{fig:lc} shows the test loss on five binary MNIST, Fashion-MNIST and CIFAR-10 tasks. At small loads the theory predicts no condensate, and 2F-KR reduces to KR, in agreement with HMC. As the load grows, units condense, the HMC test loss departs from KR, and 2F-KR follows it. On CIFAR-10 a condensate appears only at the largest training set, so KR remains accurate throughout. The training loss and the bulk $Q$ confirm the same picture on all tasks~\cite[Fig.~S1]{SM}.

%=====================================================================
\paragraph*{Data-averaged case.}%
For a multi-index teacher $y=g(\eta)$ that depends on the input through $\eta=\Theta^\T x\in\R^k$, with $\Theta\in\R^{N_0\times k}$, $k=O(1)$, and inputs $x\sim\N(0,\one_{N_0})$, the average over the data can be carried out on the same decomposition, in the limit $P,N,N_0\to\infty$ with $\alpha=P/N_0$ and $N=N_0$. The step that makes this tractable is the KR treatment of the bulk. For isotropic inputs at $P\propto N_0$, NNGP kernels are to leading order $\kappa_0 \mathbf{1}\mathbf{1}^\top +\kappa_1XX^\T/N_0+\kappa_*\one$, as for inner-product kernels~\cite{elkaroui}, with $\kappa_0,\kappa_1$, $\kappa_*$ the mean, linear and nonlinear powers of $\sigma$; the bulk is then a \emph{single linear unit}~\cite{cui,ghorbani,mei_rf,hu_lu,aguirre_franz} $w_0\sim\N(0,\one)$ with readout $s_Q=(Q\kappa_1/\lambda_1)^{1/2}$, plus white noise of variance $T_Q=T+Q\kappa_*/\lambda_1$~\cite[Sec.~S4]{SM}. Writing the condensed readouts as $v_a=c_a\sqrt N$, sector $m$ becomes the partition function of a generalized linear model with $d=m+1$ student vectors $W=(w_0,w_1,\dots,w_m)$ and likelihood
\begin{equation}
P_{\rm out}(y|\mathbf h)=\N\Big(y;\textstyle\sum_{a}c_a\sigma(h_a)+s_Q h_0 + b_0,\,T_Q\Big),
\end{equation}
with $\mathbf h=W^\T x/\sqrt{N_0}$, where the offset $b_0$ absorbs the constant mode of the kernel (zero for erf). For fixed $Q,c,b_0$, this corresponds to a committee machine of $m$ hidden units and readouts $c_a$, with an additional linear unit and at temperature $T_Q$. The model is mismatched with the teacher in prior, noise and architecture. The wide student has become effectively narrow, and we carry out the replica calculation~\cite{mpv,gardner,sst} along the lines of committee machines~\cite{aubin,perez_ortiz}; however, $Q,c$ and the width $m$ of the condensate committee are selected self-consistently. Under replica symmetry, the free entropy density of the $m$ sector is, with teacher overlaps $\Mm=W^\T\Theta/\sqrt{N_0}$, self-overlap $\Rm=W^\T W/N_0$, inter-replica overlap $q$ and $V=\Rm-q$,
\begin{multline}
\Phi_m=\max_{Q,c,b_0}\Big[\tfrac12(\log Q-Q+1)-\tfrac12\lambda_1|c|^2\\
+\operatorname*{extr}_{\Mm,q,V}\big(G_S+\alpha\,G_E\big)\Big],
\label{eq:Phim}
\end{multline}
with the entropic and energetic terms
\begin{align}
G_S&=\tfrac12\log\det V+\tfrac12\tr V^{-1}(q-\Mm\Mm^\T)\nonumber\\
&\quad-\tfrac12\tr\Lambda(q+V)+\tfrac12\log\det\Lambda+\tfrac d2,\nonumber\\
G_E&=\mathbb E_{\eta,\zeta}\log\int d\mathbf h\,\N(\mathbf h;\omega,V)\,P_{\rm out}\big(g(\eta)\,|\,\mathbf h\big),\nonumber
\end{align}
where $\Lambda=\mathrm{diag}(1,\lambda_0,\dots,\lambda_0)$ is the prior precision of the $d$ student vectors, $\omega=\Mm\eta+(q-\Mm\Mm^\T)^{1/2}\zeta$, and $\eta$, $\zeta$ are standard Gaussian vectors~\cite[Sec.~S4]{SM}. $N_0\Phi_m$ is the data average of $\mathcal E^*_m$, and $F(m)=\log\binom Nm+N_0(\Phi_m-\Phi_0)$. 

The posterior is dominated by the sector with the largest $\Phi_m$. At $m=0$ the theory is the data average of KR, so KR works as long as no condensed sector wins. Each condensation is a first-order transition: a branch of condensed solutions appears at a spinodal and overtakes the previous sector at $\alpha_c$. 
Condensation differs in this way from specialization in committee machines, which can also be continuous~\cite{biehl_sa,aubin,afanah}.

We compare the replica predictions with HMC sampling of the exact posterior at $N=N_0=250$ and $500$ (Fig.~\ref{fig:3}). For a ReLU student network and a ReLU single-index teacher, $y=\mathrm{relu}(\eta)-1/\sqrt{2\pi}$, the theory predicts a transition at $\alpha_c\simeq2.05$, above which one unit condenses and the test loss drops well below KR. HMC follows the condensed branch after the transition, with quantitative agreement.

For a two-index teacher $y=\mathrm{erf}(\eta_1)+\gamma\,\mathrm{erf}(\eta_2)$, KR again sees only the linear part of the teacher, i.e.\ the single direction $\eta_1+\gamma\eta_2$, and the two directions are resolved only by condensation. The theory gives a staircase of first-order transitions at $\gamma=0.5$ ($\alpha_{c1}\simeq3.9$, $\alpha_{c2}\simeq10.1$), from KR to two units specialized to distinct teacher directions; HMC follows both after the transitions [Fig.~\ref{fig:3}(b)]. 
Near each transition, finite-size chains can remain on a metastable branch, as expected for first-order transitions~\cite[Fig.~S2]{SM}. Cascades of this kind have been predicted for optimal algorithms and Bayes-optimal estimators~\cite{troiani_staircase,defilippis_hier}, and gradient-based training shows an analogous staircase~\cite{abbe_staircase,abbe_leap}. Here they also appear in the equilibrium posterior of a wide, mismatched student at finite temperature.

%=====================================================================
\paragraph*{Discussion.}
Bayesian networks leave the regime of kernel renormalization at large load through the condensation of a finite number of hidden units, while the rest of the layer remains a renormalized, depleted kernel. Feature learning in the standard parametrization is thus neither a pure rescaling~\cite{li,pacelli} nor a high-dimensional adaptation of the kernel~\cite{seroussi,rubin_multiscale}: the posterior kernel is a rescaled NNGP kernel plus a term of rank $m$. In the standard scaling this reconciles KR with the Gaussian-plus-specialized picture of Ref.~\cite{rubin_grok}: the Gaussian component is the KR bulk, and specialization is confined to a few units on top of it. 
The condensate plays at fixed data a role similar to the specialization phase of Bayes-optimal extensive-width networks~\cite{barbier_prx}, but only a few units can pay for leaving the bulk, already at $P\propto N$. 
%For Gaussian-input teachers the transition is first order; whether the onset we observe on real data sharpens in the same way is left open.

Open directions include condensates in deep networks, where the decomposition extends layer by layer and units can condense in any layer, and the approach to mean-field scaling, where bounded activations develop redundant codes~\cite{vanmeegen} akin to an extensive condensate sector. 

% keep the acknowledgments and the references out of the table of contents of the Supplemental Material
\let\origaddcontentsline\addcontentsline
\renewcommand{\addcontentsline}[3]{}
\begin{acknowledgments}
\emph{Acknowledgements.} R.P. is funded by the French National Research Agency (ANR) under the project ANR-26-CE57-2109 (HiPACO). P.B.'s work is supported by the European Union's Horizon Europe research and innovation programme under the Marie Skłodowska-Curie Grant Agreement No.~101279927.

\emph{Use of AI tools.} This work was carried out in collaboration with Claude (Opus 5.5 and Fable 5.2, Anthropic). Claude contributed to the derivation of the results (including the replica calculation, the approximate Gaussian closure and the distribution of the bulk readouts), wrote code for posterior sampling, theory and figures, and helped writing the text of this Letter and of the Supplemental Material. The intended functioning of the code was validated through consistency checks, experiments testing theory predictions in sampling experiments, and by benchmarking it against cases where human-written code was available. The authors take full responsibility for the manuscript's content and results. Code and data are available at~\cite{code_2fkr}.
\end{acknowledgments}

% References cited only inside the Supplemental Material note (see the SM entry in refs.bib) 
\nocite{cho_saul,duane,neal_hmc,hoffman,numpyro,bonnet,price,opper_archambeau,liao_couillet,barbier_glm,stein,marchenko_pastur,barbier_rs,camilli26a,camilli26b}

%\bibliography{refs}

\let\addcontentsline\origaddcontentsline

%%%%%%%%%%%%%%%%%% SM %%%%%%%%%%%%%%%%%

% from here for arxiv addition of supplemental material
\clearpage
\onecolumngrid
\setcounter{equation}{0}\setcounter{figure}{0}
\setcounter{table}{0}\setcounter{section}{0}
\renewcommand{\theequation}{S\arabic{equation}}
\renewcommand{\thefigure}{S\arabic{figure}}
\renewcommand{\thetable}{S\arabic{table}}
\renewcommand{\thesection}{S\arabic{section}}
\renewcommand{\thesubsection}{\thesection.\arabic{subsection}}
\renewcommand{\theHequation}{S\arabic{equation}}  % unique hyperref anchors
\renewcommand{\theHfigure}{S\arabic{figure}}
\renewcommand{\theHtable}{S\arabic{table}}
\renewcommand{\theHsection}{S\arabic{section}}
\setcounter{secnumdepth}{2}

\begin{center}\textbf{\Large Supplemental Material}\end{center}

\tableofcontents

\section{Setting, data and posterior sampling}\label{S:sm:setting}
We consider a network with one hidden layer of $N$ units, 
\begin{equation}
    f(x)=\frac{1}{\sqrt{N}}\sum_{i=1}^Nv_i\,\sigma(w_i\cdot x/\sqrt{N_0}) \, ,
\end{equation}
acting on inputs $x\in\R^{N_0}$. The hidden weights and the readouts have Gaussian priors, $w_i\sim\N(0,\one/\lambda_0)$ and $v_i\sim\N(0,1/\lambda_1)$, and the likelihood is Gaussian with variance $T$, so that the posterior of $\theta=(W,v)$ given the training set $\mathcal D=\{(x^\mu,y^\mu)\}_{\mu=1}^P$ is
\begin{equation}
p(\theta|\mathcal D)\propto\exp\Big[-\frac{1}{2T}\sum_\mu\big(y^\mu-f(x^\mu)\big)^2-\frac{\lambda_1}{2}\sum_iv_i^2-\frac{\lambda_0}{2}\sum_i|w_i|^2\Big].
\end{equation}
We call output pattern of unit $i$ the vector $\phi_i\in\R^P$ of its activations on the training inputs, $\phi_i^\mu=\sigma(w_i\cdot x^\mu/\sqrt{N_0})$, and collect the patterns in the $P\times N$ matrix $\Phi=(\phi_1,\dots,\phi_N)$. Averaged over the prior of a single unit, they give the NNGP kernel $K^{\mu\nu}=\E{\phi^\mu\phi^\nu}_{\rm prior}$~\cite{neal,lee_nngp}. In terms of the input overlaps $C=XX^\T/(\lambda_0N_0)$, the kernel of the erf activation is~\cite{williams}
\begin{equation}
K^{\mu\nu}=\frac2\pi\arcsin\frac{2C^{\mu\nu}}{\sqrt{(1+2C^{\mu\mu})(1+2C^{\nu\nu})}},
\end{equation}
while for the ReLU activation it is the arc-cosine kernel~\cite{cho_saul}
\begin{equation}
K^{\mu\nu}=\frac{\sqrt{C^{\mu\mu}C^{\nu\nu}}}{2\pi}\big[\sin\theta^{\mu\nu}+(\pi-\theta^{\mu\nu})\cos\theta^{\mu\nu}\big],\qquad\cos\theta^{\mu\nu}=\frac{C^{\mu\nu}}{\sqrt{C^{\mu\mu}C^{\nu\nu}}}.
\end{equation}

\paragraph{Real data.} Unless otherwise stated $T=0.05$, $\lambda_0=\lambda_1=1$ and $N=1000$. The training set is a random subset of $P$ images of two classes, drawn with a fixed seed, and the test set consists of $P_t=1000$ images of the same classes from the test split. The class with the smaller index is labeled $-1$ and the other $+1$. The pixels are standardized with the global mean and standard deviation of the training subset. The inputs have dimension $N_0=784$ for MNIST and Fashion-MNIST and $N_0=3072$ for the color images of CIFAR-10.

\paragraph{Hamiltonian Monte Carlo.} We sample the joint posterior of the hidden weights and the readouts, $\theta=(W,v)$, by HMC~\cite{duane,neal_hmc} in its No-U-Turn form~\cite{hoffman}, as implemented in NumPyro~\cite{numpyro}. During the warm-up, NUTS adapts the leapfrog step size and the diagonal mass matrix to a target acceptance of $0.8$. To ensure equilibrium sampling, we discard the first $100$--$1000$ saved samples as thermalization and estimate the ensemble mean over the thermalized chain. On the same configurations we also estimate the errors using the blocking method (see Ref.~\cite{baglioni_prl} for a detailed description).

\paragraph{Observables.} We measure the generalization through the Bayesian test loss, that is the squared error at a new point $(x_0,y_0)$ averaged over the posterior, $\E{(y_0-f(x_0))^2}=(y_0-\Gamma)^2+\sigma^2$, where $\Gamma$ and $\sigma^2$ are the posterior mean and variance of $f(x_0)$. In our experiments, we report its average over the test set. Also in every saved sample we sort the conditional readout means $z_i=|\bar v_i|\sqrt{\lambda_1}$, with $\bar v$ given by Eq.~\eqref{S:eq:vbar} below, in decreasing order and compute the ratios $z_{(j)}/z_{(j+1)}$ between consecutive readouts. If the largest of these ratios is at least $1.55$, the $j$ units above it are condensed. Otherwise no unit is condensed. We restrict the search to the ratios among the $20$ largest readouts, because deep in the bulk the readouts are close to zero and the ratio between two neighbors can be large by chance. The value $1.55$ is close to the $99.9\%$ quantile of the largest of these ratios for a purely Gaussian bulk of $1000$ units, so that a bulk without condensate is mistaken for one in about $0.1\%$ of the samples. The criterion uses only the HMC samples, with no reference to the prior width. In this way, the bulk renormalization is $Q_{\rm bulk}=\lambda_1\E{v_i^2}_{\rm bulk}$, with $\E{v_i^2}=\bar v_i^2+\mathrm{Var}(v_i)$ averaged over the non-condensed units in each sample and then over the samples.

\paragraph{Collapsed model.} Given $W$ the training outputs are Gaussian in the readouts, so $y\,|\,W\sim\N(0,T\one+\hat K(W))$ with $\hat K=\Phi\Phi^\T/(\lambda_1N)$ and
\begin{equation}
p(W|\mathcal D)\propto\prod_ie^{-\lambda_0|w_i|^2/2}\;\N\big(y;0,T\one+\hat K(W)\big).
\label{S:eq:collapsed}
\end{equation}
For fixed $W$, the readouts are Gaussian with mean and covariance
\begin{equation}
\bar v=\Big(\lambda_1\one+\frac{\Phi^\T\Phi}{TN}\Big)^{-1}\frac{\Phi^\T y}{T\sqrt N},\qquad
\mathrm{Cov}(v)=\Big(\lambda_1\one+\frac{\Phi^\T\Phi}{TN}\Big)^{-1}.
\label{S:eq:vbar}
\end{equation}
Note that the theory of Secs.~\ref{S:sm:decomposition}--\ref{S:sm:closure} is built on this collapsed model, in which the readouts are integrated out analytically and only the hidden weights remain. In the simulations we sample instead the full posterior of $(W,v)$, as described above. The two descriptions are equivalent: Eq.~\eqref{S:eq:collapsed} is the marginal of the full posterior over $W$, so the statistics of $W$ are the same, and the readouts enter our observables only through their conditional mean and covariance, Eq.~\eqref{S:eq:vbar}, which we evaluate exactly on every sampled $W$.

\section{Exact decomposition into condensate sectors}\label{S:sm:decomposition}
\paragraph{Any depth.} For a network with $L$ hidden layers, the readouts of the last layer are integrated out, and the auxiliary field $\fb$ makes the integrand a product over the units of each layer, conditionally on the layers below. Splitting the single-unit weight space of layer $\ell$ into ${\mathcal C}_\ell$ and its complement and expanding each product by the binomial theorem gives the generalization of Eq.~(1) of the main text, $Z=\sum_{m_1,\dots,m_L}\prod_\ell\binom{N_\ell}{m_\ell}Z_{m_1\dots m_L}$, exactly. The bulk of each layer is then treated by the Gaussian-equivalent kernel renormalization, with one scalar order parameter per layer~\cite{baglioni_wishart}. In the following, we give the derivation for one hidden layer, $L=1$.

\paragraph{Auxiliary field.} Writing $\N(y;0,\Sigma)\propto\int d\fb\,e^{i\fb\cdot y-\frac12\fb^\T\Sigma\fb}$, the term $\frac12\fb^\T\hat K\fb=\sum_i(\fb\cdot\phi_i)^2/(2\lambda_1N)$ is a sum over units and the integral over $W$ factorizes,
\begin{equation}
Z=\int d\fb\;e^{i\fb\cdot y-\frac T2|\fb|^2}\,G(\fb)^N,\qquad G(\fb)=\int d\mu_0(w)\,\exp\Big[-\frac{(\fb\cdot\phi(w))^2}{2\lambda_1N}\Big],
\label{S:eq:exact}
\end{equation}
exactly for any $N_0,N,P$~\cite{pacelli}.

\paragraph{Sectors.} Let ${\mathcal C}\subset\R^{N_0}$ be any measurable set of single-unit weights and $G=G_{\mathcal C}+G_{\bar {\mathcal C}}$ the corresponding split of the integral. The binomial theorem gives
\begin{equation}
Z=\sum_{m=0}^N\binom Nm Z_m,\qquad Z_m=\int d\fb\;e^{i\fb\cdot y-\frac T2|\fb|^2}\,G_{\mathcal C}(\fb)^m\,G_{\bar {\mathcal C}}(\fb)^{N-m},
\label{S:eq:sectors}
\end{equation}
where $Z_m$ is the contribution of configurations in which a given set of $m$ units lies in $\mathcal C$. The decomposition is exact for any $\mathcal C$. In practice the choice of $\mathcal C$ does not matter, as long as it separates condensed units from prior-like ones. Concretely, $\mathcal C$ is defined operationally: a unit is in $\mathcal C$ if it does not relax to the prior in the approximate Gaussian closure (Sec.~\ref{S:sm:closure}).

\paragraph{The normal fluid.} We assume that a unit drawn from the prior is exponentially unlikely, $e^{-O(N_0)}$, to fall in the condensed basin $\mathcal C$, so that the restriction $w\notin {\mathcal C}$ can be dropped for the $N-m$ units in $\bar {\mathcal C}$. For these units we take the KR ansatz~\cite{li,pacelli,baglioni_prl}: under the prior $\fb\cdot\phi(w)$ is Gaussian with variance $\fb^\T K\fb$, so that $G_{\bar {\mathcal C}}(\fb)\simeq(1+\fb^\T K\fb/(\lambda_1N))^{-1/2}$. As in the equivalent Wishart ansatz for one hidden layer~\cite{baglioni_wishart}, no conjugate variable is needed: a power of $G_{\bar {\mathcal C}}$ is the Laplace transform of a Gamma density,
\begin{equation}
G_{\bar {\mathcal C}}^{\,n}=\int_0^\infty dQ\,\gamma_n(Q)\,\exp\Big[-\frac{Q}{2\lambda_1}\fb^\T K\fb\Big],\qquad
\gamma_n(Q)=\frac{(N/2)^{n/2}}{\Gamma(n/2)}\,Q^{\frac n2-1}e^{-\frac N2Q},
\label{S:eq:gamma}
\end{equation}
that is, $NQ\sim\chi^2_n$; we use it with $n=N-m$. This is an identity, $Q$ is the only order parameter and the normal fluid is a Gaussian factor in $\fb$ with kernel $QK/\lambda_1$. For Gaussian features $Q=\lambda_1\sum_iv_i^2/N$, the squared norm of the readouts of the normal units. With $A(Q)=T\one+QK/\lambda_1$ and $a=A^{-1}y$, the $m=0$ sector gives $Z_0\propto\int dQ\,e^{-\frac N2S^{(N)}_{\rm KR}(Q)}$ with the KR action $S^{(N)}_{\rm KR}=Q-\log Q+N^{-1}[\log\det A+y^\T A^{-1}y]$, up to $O(1/N)$. Its saddle point is given by Eq.~\eqref{S:eq:saddle} below at $m=0$, and the predictor is the NNGP one with $K\to QK/\lambda_1$. This is the two-variable action of Refs.~\cite{li,pacelli,baglioni_prl} evaluated at the saddle point of the variable conjugate to $Q$.

\paragraph{Woodbury split of the condensed sector.} For $m\ge1$ we collect the condensed weights in $W_c=(w_1,\dots,w_m)$, write $\phi_c=\phi(w_c)$, and let $C=(\phi_1,\dots,\phi_m)/\sqrt{\lambda_1N}$ be the matrix of the condensed features. The $\fb$ integral is Gaussian with covariance $A+CC^\T$, and by the matrix determinant lemma and the Woodbury identity $\N(y;0,A+CC^\T)=\N(y;0,A)\,e^{R_m}$ with
\begin{equation}
R_m(W_c;Q)=\tfrac12\,b^\T(\one_m+M)^{-1}b-\tfrac12\log\det(\one_m+M),\qquad
b_c=\frac{\phi_c^\T a}{\sqrt{\lambda_1N}},\quad M_{cd}=\frac{\phi_c^\T A^{-1}\phi_d}{\lambda_1N}.
\label{S:eq:Rm}
\end{equation}
Hence, exactly within the KR ansatz,
\begin{equation}
Z_m\propto\int dQ\,\gamma_{N-m}(Q)\,\N(y;0,A)\,\mathcal Z_m(Q),\qquad
\mathcal Z_m(Q)=\int_{{\mathcal C}^m}\prod_{c=1}^md\mu_0(w_c)\,e^{R_m(W_c;Q)},
\label{S:eq:Zm}
\end{equation}
that is, $Z_m\propto c_m\int dQ\,e^{-\frac N2S^{(N-m)}_{\rm KR}(Q)}\mathcal Z_m(Q)$ with $S^{(N-m)}_{\rm KR}=S^{(N)}_{\rm KR}+\frac mN\log Q$ and $c_m=(N/2)^{(N-m)/2}/\Gamma(\frac{N-m}2)$ the normalization of $\gamma_{N-m}$, which depends on the sector. For $m=1$, $R_1=\frac{b^2}{2(1+M)}-\frac12\log(1+M)$ is the log-ratio of the exact conditional of one unit given the KR bulk to its prior. The vector $a=A^{-1}y=(y-f_{\rm bulk})/T$, with $f_{\rm bulk}=(QK/\lambda_1)A^{-1}y$ the mean predictor of the bulk on the training set, is the residual of the bulk: a condensed unit is rewarded for aligning its output pattern with the training errors of the bulk, which act as effective labels for the condensate. By Cauchy--Schwarz in the metric $A^{-1}$, $b^2\le(y^\T a)M$ and $R_1<\frac12y^\T A^{-1}y$.

\paragraph{Per-sector saddle point and back-reaction.} Each term of Eq.~\eqref{S:eq:sectors} is evaluated by Laplace at its own saddle $Q_m$. With
\begin{equation}
\mathcal E_m(Q)=\log\gamma_{N-m}(Q)-\frac12\big[\log\det A+y^\T A^{-1}y\big]+\log\mathcal Z_m(Q),
\end{equation}
stationarity gives, at large $N$,
\begin{equation}
\frac{N-m}{N}\frac{1}{Q_m}=1+\frac1N\Big[\mathrm{Tr}\big(A^{-1}\tfrac K{\lambda_1}\big)-a^\T\tfrac K{\lambda_1}a\Big]_{Q_m}-\frac2N\frac{\partial\log\mathcal Z_m}{\partial Q}\Big|_{Q_m},
\label{S:eq:saddle}
\end{equation}
with $\partial_{Q}\log\mathcal Z_m=\E{\partial_{Q}R_m}_m$ over the sector measure. Because $\log\mathcal Z_m=O(N)$ shifts $Q$ by $O(1)$, different sectors peak at different $Q$. The term-by-term Laplace evaluation is then the correct asymptotics; a common saddle is correct only when a single sector dominates, in which case the two coincide. With $\mathcal E_m^*=\mathcal E_m(Q_m)$, the sector weights are
\begin{equation}
F(m)=\log\binom Nm+\mathcal E_m^*-\mathcal E_0^*,\qquad\pi_m\propto e^{F(m)},
\label{S:eq:Fm}
\end{equation}
dominated at large $N$ by $m^*=\arg\max_mF(m)$.

\paragraph{Predictor.} Including the test point in $\fb$, denoting the test-test and test-train elements of the two-fluid kernel $K_R$ as $\kappa_R$, the predictor at fixed condensate configuration is a GP with this kernel, conditional mean $\Gamma$ and variance $\sigma^2$
\begin{gather}
K_R=\frac{Q}{\lambda_1}K+\frac{1}{\lambda_1N}\sum_c\phi_c\phi_c^\T,\qquad\Gamma(x_0)=\kappa_R(x_0)^\T(T\one+K_R)^{-1}y,\nonumber\\
\sigma^2(x_0)=\kappa_R(x_0,x_0)-\kappa_R(x_0)^\T(T\one+K_R)^{-1}\kappa_R(x_0),
\label{S:eq:pred}
\end{gather}
so that averaged over the sector measure, $\E{\epsilon_g}_m=(y_0-\E\Gamma)^2+\E{\sigma^2}+\mathrm{Var}(\Gamma)$.

% end of removed section % >< RIP ><

\section{Approximate Gaussian closure}\label{S:sm:closure}
\subsection{Optimal Gaussian and approximate closure}
For any normalized density $q$ of the weights of the $m$ condensed units, Jensen's inequality gives the Gibbs--Bogoliubov bound
\begin{equation}
\log\mathcal Z_m\ge L_m=\E{R_m}_q-\mathrm{KL}(q\|\mu_0),
\label{S:eq:fm}
\end{equation}
where $\mu_0$ also denotes the prior $\prod_c\mu_0(w_c)$ of the $m$ units. The gap is $\log\mathcal Z_m-L_m=\mathrm{KL}(q\|p_m)$, with $p_m\propto\prod_cd\mu_0(w_c)\,e^{R_m}$ the sector measure, so that the bound is tight for $q=p_m$. We evaluate it on independent Gaussians, $q=\prod_aq_a$ with $q_a=\N(\bar w_a,\Sigma_a)$. For this family $\E{R_m}_q$ can be estimated by sampling, and the divergence from the Gaussian prior $\mu_0=\N(0,\one/\lambda_0)$ is explicit,
\begin{equation}
\mathrm{KL}(q\|\mu_0)=\frac12\sum_{a=1}^m\big[\lambda_0\mathrm{Tr}\,\Sigma_a+\lambda_0|\bar w_a|^2-N_0-\log\det(\lambda_0\Sigma_a)\big].
\label{S:eq:kl}
\end{equation}
By the Bonnet and Price theorems~\cite{bonnet,price,opper_archambeau}, the best Gaussian, i.e.\ the one that maximizes $L_m$, obeys
\begin{equation}
\lambda_0\bar w_a=\E{\nabla_{w_a}R_m}_q,\qquad
\Sigma_a^{-1}=\lambda_0\one-\E{\nabla^2_{w_a}R_m}_q .
\label{S:eq:stein}
\end{equation}
The gradient and the Hessian of $R_m$ are explicit functions of the weights, but their averages over $q$ have no closed form, and Eq.~\eqref{S:eq:stein} is implicit in $\bar w_a$ and $\Sigma_a$; the closure below evaluates them at zero fluctuations, that is with $q$ concentrated at its mean, where they become explicit. In this limit the first condition becomes
\begin{equation}
    \lambda_0\bar w_a=\nabla_{w_a}R_m(\bar W_a), \qquad W_a = (\bar w_1,\dots,\bar w_m),
\end{equation}
which fixes the mean of the Gaussian and can be solved numerically by computing the stationary point of $R_m-\tfrac{\lambda_0}{2}\sum_a|w_a|^2$. Since $R_m$ depends on $w_a$ only through the pre-activations $h_a=Xw_a/\sqrt{N_0}$, the second condition gives
\begin{equation}
\Sigma_a^{-1}=\lambda_0\one+\frac1{N_0}X^\T\Lambda_aX,\qquad\Lambda_a=-\E{\nabla^2_{h_a}R_m}_q\in\R^{P\times P}.
\label{S:eq:prec}
\end{equation}
This form is exact for the optimal Gaussian: the fluctuations are those of the prior in the directions orthogonal to the training inputs, and the data enter through a single $P\times P$ matrix. At large $N$ with $m$ finite, the readouts $u=(\one_m+M)^{-1}b$ freeze at values of order $\sqrt N$ while the weights keep $O(1)$ fluctuations, and with $c_N=1/\sqrt{\lambda_1N}$, $S_a=\mathrm{diag}\,\sigma'(h_a)$ and $r=A^{-1}(y-f^*)$, where $f^*=\sum_cu_c\phi_c/\sqrt{\lambda_1N}$,
\begin{equation}
-\nabla^2_{h_a}R_m\simeq\frac{u_a^2}{\lambda_1N}\,S_aA^{-1}S_a-c_Nu_a\,\mathrm{diag}\big(\sigma''(h_a)\odot r\big).
\label{S:eq:lambda}
\end{equation}
The first (Gauss--Newton) term is positive and of order one; the second, the curvature of $\sigma$ weighted by the residual, vanishes for ReLU. The terms we omit are smaller by $O(1/N)$ or of low rank, and come from the response of the readouts. As for the first condition, we drop the average over $q$ in $\Lambda_a$ and evaluate the right-hand side of Eq.~\eqref{S:eq:lambda} at the mean, replacing $w_a$ with $\bar w_a$ in $h_a$, $S_a$, $u$ and $r$. Since Eq.~\eqref{S:eq:fm} holds for any $q$, $L_m$ remains a lower bound on $\log\mathcal Z_m$.

\subsection{Implementation of the closure}
\begin{figure}[!htbp]\centering\includegraphics[width=\linewidth]{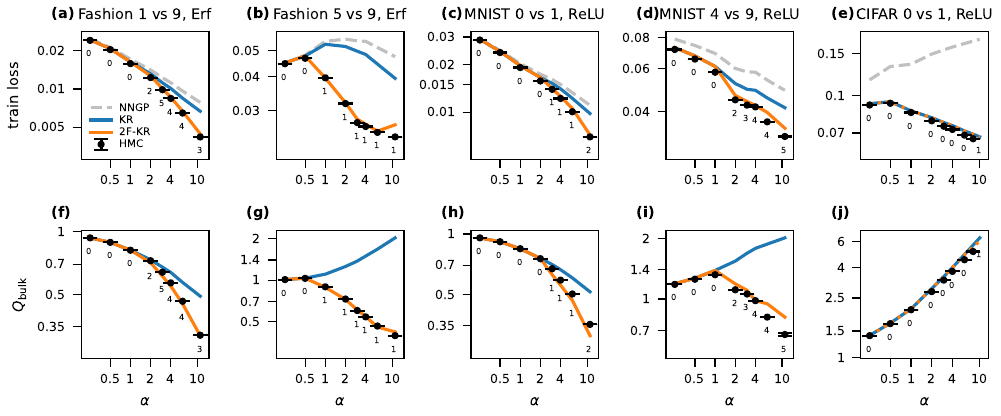}
\caption{\textbf{Training error and bulk renormalization on real data}, for the five tasks of Fig.~2 of the main text, with $N=1000$, $T=0.05$ and $\lambda_0=\lambda_1=1$. The top row, panels (a)--(e), shows the training error against the load $\alpha=P/N$: the NNGP limit (grey dashed lines), KR (blue lines), 2F-KR with the approximate Gaussian closure (orange lines, dotted in (e)) and HMC sampling of the full network (black dots). The bottom row, panels (f)--(j), shows the bulk renormalization $Q_{\rm bulk}$ predicted by KR and 2F-KR and measured in HMC as $\lambda_1\E{v_i^2}$ averaged over the bulk units. The bulk is made of all units except the condensed ones, i.e.\ those separated from the remaining readouts by a gap, with a ratio of at least $1.55$ between consecutive sorted readouts (see Sec.~\ref{S:sm:setting} for details). In all panels the black numbers give the number $m^*$ of condensed units selected by 2F-KR.}
\label{S:fig:real}
\end{figure}

In Eq.~\eqref{S:eq:lambda} we keep the Gauss--Newton term and the curvature term, the latter clipped to its positive part so that the precision is positive definite:
\begin{equation}
\Lambda_a=\frac{u_a^2}{\lambda_1N}S_aA^{-1}S_a+\mathrm{diag}\big[-c_Nu_a\,\sigma''(h_a)\odot r\big]_+ .
\label{S:eq:clip}
\end{equation}
The closure has no free parameter and is not exact: it neglects the shift of the mean by the fluctuations, the rank-one response terms and the non-Gaussian part of the sector measure. The procedure is:
\begin{enumerate}
\item \emph{KR sector.} We solve KR for $Q_0$ and set $F(0)=0$.
\item \emph{Directions.} For $m=1$, we find the condensed direction $\bar w$ (the mean of the Gaussian) by maximizing $R_m(w;Q)-\frac{\lambda_0}2|w|^2+\log\gamma_{N-m}(Q)-\frac12[\log\det A+y^\T A^{-1}y]$ jointly over $w\in\R^{N_0}$ and $Q$, from several initial conditions. If every optimization returns a unit with squared norm smaller than $10^{-3}N_0/\lambda_0$ or with a readout $|u|<3$ in units of the prior standard deviation, the sector is discarded. Otherwise, steps 3--5 are run for each solution found, and the one with the largest value of $F(m)$ (see step 5) is kept as the condensed direction $\bar w$. For $m>1$, we maximize the same function over $W\in\R^{m\times N_0}$ and $Q$, starting from the solution with $m-1$ units plus one new unit. The new sector is discarded, or retained with directions $\bar w_a$, according to the same criteria as above. For details on the initialization of the new unit and on the optimization strategy, see the documentation in~\cite{code_2fkr}.
\item \emph{Fluctuations.} Given the directions $\bar w_a$, we compute $\Lambda_a$ from Eq.~\eqref{S:eq:clip} and $\Sigma_a$ from Eq.~\eqref{S:eq:prec}, so that the Gaussian $q_a=\N(\bar w_a,\Sigma_a)$ is fully defined. We then sample from this Gaussian to estimate the average $\E{R_m}_q$ by Monte Carlo (with $\sim10^2$ samples).
\item \emph{Bulk.} We build $L_m$ and, at fixed $q$, we find the bulk renormalization $Q_m$ by maximizing $\log\gamma_{N-m}(Q)-\frac12[\log\det A+y^\T A^{-1}y]+L_m(Q)$.
\item \emph{Occupation.} We compute $F(m)$ from Eq.~\eqref{S:eq:Fm} with $\log\mathcal Z_m\to L_m$. The number of condensed units is $m^*=\arg\max_mF(m)$. Note that condensed units in different directions occupy different basins, so the binomial coefficient is replaced by $N!/[(N-m)!\prod_ck_c!]$, with $k_c$ the number of copies in basin $c$. For odd $\sigma$, the two signs of $w_a$ contribute $m\log2$.
\end{enumerate}
The predictor is the Gaussian process with kernel $K_R$ of Eq.~\eqref{S:eq:pred}, averaged over samples of $q$ in the sector with $m^*$ condensed units. The full eigenbasis of $K$ is used at every $P$. Figure~\ref{S:fig:real} shows the bulk renormalization and the training error of KR and 2F-KR on all tasks.

\subsection{Bulk readouts from the theory}\label{S:sm:bulk}
Consider one bulk unit in sector $m$, with the other units at the saddle point of the sector and the condensed features included in $A$. Given its hidden weights, its readout is Gaussian, with mean and variance in units of the prior standard deviation
\begin{equation}
\bar v\sqrt{\lambda_1}=\frac{b}{1+M},\qquad \mathrm{Var}(v\sqrt{\lambda_1})=\frac{1}{1+M},
\end{equation}
with the overlap $b=\phi^\T A^{-1}y/\sqrt{\lambda_1N}$ and $M=\phi^\T A^{-1}\phi/(\lambda_1N)$ of Eq.~\eqref{S:eq:Rm}. Under the KR ansatz, $b$ is Gaussian under the prior with variance $s^2=y^\T A^{-1}KA^{-1}y/(\lambda_1N)$, and $M$ self-averages to $\tr(A^{-1}K)/(\lambda_1N)$. The tilt $e^{R_1}$ keeps $b$ Gaussian, with variance $s^2(1+M)/(1+M-s^2)=Q(1+M)s^2$, since the KR saddle point [Eq.~\eqref{S:eq:saddle} at $m=0$] reads $1/Q=1+M-s^2$. Hence
\begin{equation}
\bar v\sqrt{\lambda_1}\sim\N\big(0,\sigma_v^2\big),\qquad \sigma_v^2=\frac{Qs^2}{1+M}=Q-\frac{1}{1+M}.
\label{S:eq:vbulk}
\end{equation}
The total second moment of the readout, $\sigma_v^2+1/(1+M)=Q$, reproduces the meaning of $Q$ as the squared norm of the bulk readouts: $Q$ splits into a frozen part, the spread of the conditional means across units, and a thermal part. In sector $m$ we use $Q_m$; the condensed features change $M$ by $O(m/N)$, which we neglect. The sorted bulk readouts are the order statistics of $N-m$ samples of $|\N(0,\sigma_v^2/\lambda_1)|$, $|\bar v|_{(i)}\simeq(\sigma_v/\sqrt{\lambda_1})\,\mathcal G^{-1}\big(1-(i-\tfrac12)/(2(N-m))\big)$, where $\mathcal G$ is the cumulative distribution function of the standard Gaussian.

\section{Replica calculation for the multi-index teacher}\label{S:sm:replica}

\paragraph{Setting.} For the network of Sec.~\ref{S:sm:setting}, with labels $y\in\R^P$ of the training inputs $X\in\R^{P\times N_0}$, the partition function is the sum over sectors Eq.~\eqref{S:eq:sectors}: $Z=\sum_m\binom NmZ_m$. In $Z_m$, $m$ given hidden units are condensed with readouts of order $\sqrt N$, and the other $N-m$ bulk units have $O(1)$ readouts. KR describes the bulk by one scalar $Q$ with the weight $\gamma_{N-m}(Q)$ of Eq.~\eqref{S:eq:gamma}, and the KR ansatz follows for the data model here from the linearization discussed below. The sector of $m$ condensed units, with weights $w_a$, output patterns $\phi_a=\sigma(Xw_a/\sqrt{N_0})\in\R^P$ and readouts $v_a$, is therefore
\begin{equation}
Z_m=\int dQ\,\gamma_{N-m}(Q)\int_{{\mathcal C}^m}\prod_{a=1}^m d\mu_0(w_a)\int\prod_{a=1}^m dv_a\,\N\big(v_a;0,\lambda_1^{-1}\big)\;\N\Big(y;\ \frac1{\sqrt N}\sum_{a=1}^mv_a\phi_a,\ A\Big),\qquad A=T\one+\frac Q{\lambda_1}K,
\label{T:eq:explicit}
\end{equation}
where $\mu_0$ is the prior of a weight vector and $K$ the NNGP kernel of the training inputs. The labels are thus fitted by a network of $m$ units, and the bulk is a Gaussian process of kernel $QK/\lambda_1$ that adds to the observation noise. Integrating out the $v_a$ gives back Eq.~\eqref{S:eq:Zm}, the form with the reward $R_m$ that is used at fixed data; for the data average they are kept, and we write $v_a=c_a\sqrt N$. 
The multi-index task averaged over consists of i.i.d.\ inputs $x_\mu\sim\N(0,\one_{N_0})$ with labels $y_\mu=g(\eta_\mu)$, where $\eta_\mu=\Theta^\T x_\mu\in\R^k$, $\Theta^\T\Theta=\one_k$ and $k=O(1)$, in the limit $P,N,N_0\to\infty$ at fixed $\alpha_0=P/N_0$ and $r=N/N_0$. In the main text, we set $N=N_0$ so $\alpha_0$ is the load $\alpha$.

\paragraph{Linearization of the bulk kernel.}
The kernel is $K^{\mu\nu}=\mathbb E_w\,\sigma(h_\mu)\sigma(h_\nu)$, where the fields $h_\mu=w\cdot x_\mu/\sqrt{N_0}$ of a prior unit are Gaussian with covariance $C^{\mu\nu}=x_\mu\cdot x_\nu/N_0$. At $C^{\mu\mu}=1$ the kernel is the series $K^{\mu\nu}=\sum_ka_k^2\,(C^{\mu\nu})^k$ with $a_k$ the Hermite coefficients of $\sigma$. For $x_\mu\sim\N(0,\one_{N_0})$, one therefore has $C^{\mu\mu} = 1 + O(N_0^{-1/2})$ and $C^{\mu\nu}=O(N_0^{-1/2})$ for $\mu\neq\nu$. At leading order, the nonlinearity thus only appears as a diagonal noise of strength $\kappa_\ast$:
\begin{equation}
K^{\mu\nu}\simeq\kappa_0+\kappa_1C^{\mu\nu}+\kappa_*\delta^{\mu\nu},\qquad \kappa_0=a_0^2=(\mathbb E\sigma)^2,\quad\kappa_1=a_1^2=(\mathbb E z\sigma(z))^2,\quad\kappa_*=\sum_{k\geq2}a_k^2=\mathbb E\sigma^2-\kappa_0-\kappa_1,
\label{T:eq:Klin}
\end{equation}
with $z\sim\N(0,1)$. We therefore replace $K$ in $A$ by $K_{\rm lin}=\kappa_0\mathbf 1\mathbf 1^\T+\kappa_1XX^\T/N_0+\kappa_*\one$.
For rigorous bounds on the remainder, we refer to Refs.~\cite{elkaroui,liao_couillet}.

By Gaussian integration, the bulk can now be rewritten as a single linear unit~\cite{cui,ghorbani,mei_rf,hu_lu,aguirre_franz}. It has effective weights $w_0\sim\N(0,\one_{N_0})$ with readout $s_Q=(Q\kappa_1/\lambda_1)^{1/2}$, plus white noise of variance $T_Q=T+Q\kappa_*/\lambda_1$ and a shared offset $b_0\,\sim\N(0,Q\kappa_0/\lambda_1)$. The distribution of the bulk residual $y' = y - \sum_a c_a \phi_a$ is:
\begin{equation}
\N\big(y';0,T\one+Q K_{\mathrm{lin}}/\lambda_1\big) = \mathbb{E}_{w_0,b_0}\,\N\big(y';\,b_0\mathbf 1+s_Q\,Xw_0/\sqrt{N_0},\,T_Q\one\big).
\label{T:eq:linunit}
\end{equation}
After this step the bulk residual depends on the data only through $Xw_0$, exactly as the condensed units depend on them through $Xw_a$; the correlation between the bulk metric and the condensed features is kept exactly, because both are averaged together in the following.

\paragraph{Effective model.}
With Eq.~\eqref{T:eq:linunit} and $v_a=c_a\sqrt N$, the Gaussian factor of Eq.~\eqref{T:eq:explicit} has the diagonal covariance $T_Q\one$ and is a product over the training patterns. The sector becomes the effective model with a linear bulk unit:
\begin{equation}
Z_m=\int\!\prod_{a=1}^m dc_a\,e^{-\frac{\lambda_1N}{2}c_a^2}\int\!dQ\,e^{\frac N2(\log Q-Q+1)}\int\!db_0\;\mathcal Z(Q,c,b_0;X),
\label{T:eq:A_Z0}
\end{equation}
\begin{equation}
\mathcal Z(Q,c,b_0;X) = \int d\mu_\Lambda(W)\prod_{\mu=1}^PP_{\rm out} \big(y_\mu\,\big|\,\mathbf h_\mu\big),\qquad
P_{\rm out}(y|\mathbf h)=\N\Big(y;\ \sum_{a=1}^mc_a\sigma(h_a) + s_Q\,h_0 + b_0,\ T_Q\Big).
\label{T:eq:A_Z}
\end{equation} 
Here, with $d=m+1$, we wrote $W=(w_0,w_1,\dots,w_m)\in\R^{N_0\times d}$, $\mathbf h_\mu=W^\T x_\mu/\sqrt{N_0}\in\R^d$, and $d\mu_\Lambda$ is the Gaussian prior of precision $\Lambda={\rm diag}(1,\lambda_0,\dots,\lambda_0)$. The weight of the bulk volume, $\frac N2(\log Q-Q+1)$, is the large-$N$ form of $\log\gamma_{N-m}(Q)$.
Student indices are labeled $a=0,1,\dots,m$, with $a=0$ the linear unit, and in the following the replica indices will be $s,t=1,\dots,n$.

\paragraph{Remarks.} 
(i) At fixed $(Q,c,b_0)$, Eq.~\eqref{T:eq:A_Z} is the partition function of a generalized linear model~\cite{barbier_glm} with $d$ student vectors, here a committee machine~\cite{aubin,perez_ortiz} with $m$ hidden units and second-layer weights $c_a$, plus a linear unit, at temperature $T_Q$, which learns a teacher with $k$ indices. Its free entropy follows from a replica calculation which is standard for such models~\cite{gardner,aubin,perez_ortiz} and is given below. What is specific to the wide network is the additional self-consistency over $(Q,c,b_0)$ and the competition of the sectors of different size $m$.
(ii) The Jacobian $dv_a=\sqrt N\,dc_a$ and the normalization of the readout prior contribute $O(\log N)$ to $\log Z_m$, and the prior of $b_0$ contributes $O(1)$; they are dropped. 
(iii) The restriction of $w_a$ to the condensed basin only prevents double counting; at the level of saddle points it amounts to keeping the saddles with $c_a\neq0$ (see \emph{Sector branches} below). 
(iv) Only the weights $W$ are replicated below, and the maximum over the self-averaging $(Q,c,b_0)$ is taken at the end. 
(v) The orthonormality of teacher directions used here for notational brevity is no restriction. If the directions have Gram matrix $\Theta^\T\Theta=\rho\succ0$ and $LL^\T=\rho$, the labels are those of the teacher $\tilde g(\xi)=g(L\xi)$ with the orthonormal directions $\tilde\Theta=\Theta L^{-\T}$, since $\tilde g(\tilde\Theta^\T x)=g(\Theta^\T x)$. All formulas then apply to $(\tilde g,\tilde\Theta)$, the overlaps with the original directions are $\Mm=\tilde\Mm L^\T$, and the overlaps between teacher directions enter only through the function $\tilde g$.

\subsection{Replica-symmetric free entropy}

\paragraph{Replicas and overlaps.}
The replica method gives the average of $\log\mathcal Z$ at fixed $(Q,c,b_0)$ as $\frac1{N_0}\mathbb{E}_X\log\mathcal Z=\lim_{n\to0}\frac1{nN_0}\log\mathbb{E}_X\mathcal Z^n$, with $\mathcal Z^n$ computed for integer $n$ by replicating $W\to W^1,\dots,W^n$. 
The patterns are i.i.d., so denoting replica indices as $s,t$:
\begin{equation}
\mathbb{E}_X\mathcal Z^n=\int\prod_{s=1}^nd\mu_\Lambda(W^s)\Big[\mathbb{E}_x\prod_{s=1}^nP_{\rm out}\big(g(\eta)\,\big|\,\mathbf h^s\big)\Big]^P,\qquad \eta=\Theta^\T x,\ \ \mathbf h^s=\frac{W^{s\T}x}{\sqrt{N_0}} .
\label{T:eq:Zn}
\end{equation}
The matrix $(\eta,\mathbf h^1,\dots,\mathbf h^n)$ is linear in the Gaussian vector $x$, and thus jointly Gaussian with zero mean and
\begin{equation}
\mathbb{E}\,\eta\eta^\T=\one_k,\qquad \mathbb{E}\,\mathbf h^s\eta^\T=\Mm ^s\equiv\frac{W^{s\T}\Theta}{\sqrt{N_0}}\in\R^{d\times k},\qquad
\mathbb{E}\,\mathbf h^s\mathbf h^{t\T}=\Rm ^{st}\equiv\frac{W^{s\T}W^t}{N_0}\in\R^{d\times d}.
\label{T:eq:overlaps}
\end{equation}
The data-average therefore depends on the weights only through the overlaps $\Mm,\Rm$.
Fixing the overlaps with a delta function gives $\mathbb{E}_X\mathcal Z^n=\int d\Mm\,d\Rm \,e^{N_0\,\mathcal S_n(\Mm ,\Rm )+P\,\mathcal E_n(\Mm ,\Rm )}$, where the entropic term $N_0\, \mathcal S_n(\Mm ,\Rm )$ is the log-volume of weights with given overlaps, measured with the prior, and the energetic term $\mathcal E_n=\log\mathbb{E}\prod_sP_{\rm out}(g(\eta)|\mathbf h^s)$ with the joint Gaussian law given by Eq.~\eqref{T:eq:overlaps}. As $P=\alpha_0N_0$, both exponents are $O(N_0)$, so the integral is evaluated at its saddle.

\paragraph{Replica symmetry.}
We compute the replica-symmetric (RS) saddle point (see discussion in Sec. S4.4): $\Mm ^s=\Mm $, $\Rm ^{ss}=\Rm $ and $\Rm ^{s\neq t}=q$; $V\equiv \Rm -q$ ($V\succeq0$ and $q-\Mm\Mm^\T\succeq0$). Here $q$ is the expected overlap between two independent samples of the posterior, so the Gram matrix of the posterior mean of the weights; and $V$ is the covariance of their thermal fluctuations. A student weight vector thus has an overlap $\Mm$ with the teacher directions, an overlap $q-\Mm\Mm^\T$ that is fixed by the particular training set but orthogonal to the teacher, and a fluctuating part $V$. Student and teacher differ in architecture, prior and noise. Unlike in the Bayes-optimal case~\cite{barbier_glm,aubin}, where the Nishimori identities leave a single overlap matrix, $\Mm$, $q$ and $V$ here are independent order parameters.

\paragraph{Entropic term.}
The entropic term is the volume of a set of vectors with a given Gram matrix, as for the spherical perceptron~\cite{gardner}. Write $W^s=\sqrt{N_0}\,\Theta\,\Mm^{s\T}+U^s$ with $\Theta^\T U^s=0$. The columns of $U^1,\dots,U^n$ are $nd$ vectors in $N_0-k$ dimensions with Gram matrix $N_0C$, where $C$ has the blocks $C^{st}=\Rm^{st}-\Mm^s\Mm^{t\T}$, and the volume of such configurations is $e^{\frac{N_0}2\log\det C}$ at leading order. Including the Gaussian prior,
\begin{equation}
\mathcal S_n=\tfrac12\log\det C-\tfrac12\sum_{s=1}^n\tr\Lambda\Rm^{ss}+\tfrac n2\big(\log\det\Lambda+d\big),
\label{T:eq:Sn}
\end{equation}
where the constant is fixed by $\mathcal S_n=0$ at the prior ($\Mm^s=0$, $\Rm^{st}=\delta_{st}\Lambda^{-1}$). Under replica symmetry $C=\one_n\otimes V+\mathbf 1_n\mathbf 1_n^\T\otimes(q-\Mm\Mm^\T)$ and $\log\det C=n\big[\log\det V+\tr V^{-1}(q-\Mm\Mm^\T)\big]+O(n^2)$, so that $G_S\equiv\lim_{n\to0}\mathcal S_n/n$ is
\begin{equation}
G_S(\Mm ,q,V)=\tfrac12\log\det V+\tfrac12\tr V^{-1}(q-\Mm\Mm^\T)-\tfrac12\tr\Lambda(q+V)+\tfrac12\log\det\Lambda+\tfrac d2.
\label{T:eq:GS}
\end{equation}
The first two terms are the entropy of the spherical perceptron, and the latter appear as under the Gaussian prior the norms of the student vectors are not fixed to the sphere. The standard derivation via conjugate order parameters $\hat\Mm$, $\hat q$, $\hat V$, needed for other priors~\cite{aubin,perez_ortiz}, gives the same result.

\paragraph{Energetic term.}
Under the RS covariance the replicas are given as
\begin{equation}
\mathbf h^s=\Mm \eta+(q-\Mm\Mm^\T)^{1/2}\zeta+V^{1/2}\xi^s,\qquad \eta\sim\N(0,\one_k),\ \zeta,\xi^s\sim\N(0,\one_d)\ \text{independent}.
\label{T:eq:rsfields}
\end{equation}
The first two terms are replica-independent, and will be called $\omega$ below. $V$ is the covariance of the replica-dependent part. Since $x$ is independent of the weights in Eq.~\eqref{T:eq:Zn}, this is the law of the pre-activation fields of a pattern on which the student has not been trained (a cavity field): $\omega$ is their thermal mean varying from pattern to pattern, and $V$ the covariance of their thermal fluctuations. 
Given $(\eta,\zeta)$ the replicas are independent, so $\mathcal E_n=\log\mathbb{E}_{\eta,\zeta}[Z_{\rm out}(g(\eta),\omega,V)]^n$ with the evidence of a single pattern
\begin{equation}
Z_{\rm out}(y,\omega,V)=\int d\mathbf h\,\N(\mathbf h;\omega,V)P_{\rm out}(y|\mathbf h),
\label{T:eq:Zout}
\end{equation}
such that
\begin{equation}
G_E(\Mm ,q,V)=\lim_{n\to0}\frac{\mathcal E_n}{n}=\mathbb{E}_{\eta,\zeta}\log Z_{\rm out}\big(g(\eta),\omega,V\big).
\label{T:eq:GE}
\end{equation}
The energetic term is thus reduced to the $d=m+1$ condensate space and $k$-dimensional teacher space.

\paragraph{Result.}
The free entropy of the sector is
\begin{equation}
\Phi_m=\lim\frac1{N_0}\mathbb{E}\log Z_m=\max_{Q,\,c\in\R^m,\,b_0}\Big[\tfrac r2(\log Q-Q+1)-\tfrac r2\lambda_1|c|^2+\operatorname*{extr}_{\Mm ,q,V}\big(G_S+\alpha_0G_E\big)\Big].
\label{T:eq:Phi}
\end{equation}
This gives Eq.~(5) of the main text for $r=1$. The components are: the weight of the bulk, the prior cost of the condensed readouts, and the free entropy of the narrow model at its stationary point in $(\Mm,q,V)$.
The binomial of Eq.~\eqref{S:eq:sectors} was dropped here, it contributes $\frac1{N_0}\log\binom Nm=O(\log N/N)$ and can be restored for approximating finite-size thresholds through $F(m)=\log\binom Nm+N_0(\Phi_m-\Phi_0)$.

\subsection{Saddle-point equations}

\paragraph{Stationarity in the inner variables $\Mm,q,V$.}
Let $\E{\cdot}$ denote the average over the fields $\mathbf h$ of one training pattern with weight $\N(\mathbf h;\omega,V)\,P_{\rm out}(y|\mathbf h)/Z_{\rm out}$, and define
\begin{equation}
g_{\rm out}(y,\omega,V)=\partial_\omega\log Z_{\rm out}=V^{-1}\big(\E{\mathbf h}-\omega\big),\qquad
\partial_\omega g_{\rm out}=V^{-1}\big(\E{\mathbf h\mathbf h^\T}-\E{\mathbf h}\E{\mathbf h}^\T-V\big)V^{-1}.
\label{T:eq:gout}
\end{equation}
The vector $g_{\rm out}\in\R^d$ is the force that a pattern exerts on the student cavity fields when incorporating its label in the inference, and $-\partial_\omega g_{\rm out}$ is the stiffness it adds to them. $g_{\rm out}$ would correspond to the output function of approximate message passing~\cite{barbier_glm,aubin}, from where we borrow its notation here. Now, the derivatives of $G_E$ follow from the heat equation $\partial_VZ_{\rm out}=\frac12\partial_\omega\partial_\omega^\T Z_{\rm out}$ and from Price's theorem~\cite{price} for the Gaussian field $\omega$, whose mean $\Mm\eta$ and covariance $q-\Mm\Mm^\T$ at given $\eta$ both depend on $\Mm$:
\begin{equation}
\partial_qG_E=\tfrac12\,\mathbb E\,\partial_\omega g_{\rm out},\qquad
\partial_VG_E=\tfrac12\,\mathbb E\big[\partial_\omega g_{\rm out}+g_{\rm out}g_{\rm out}^\T\big],\qquad
\partial_\Mm G_E=\mathbb E\big[g_{\rm out}\eta^\T\big]-\mathbb E\big[\partial_\omega g_{\rm out}\big]\Mm ,
\label{T:eq:dGE}
\end{equation}
with $\mathbb E=\mathbb E_{\eta,\zeta}$ and $y=g(\eta)$. Stationarity of $G_S+\alpha_0G_E$ then gives for $\Mm,q,V$
\begin{equation}
V^{-1}=\Lambda-\alpha_0\,\mathbb E\,\partial_\omega g_{\rm out},\qquad
\Lambda\,\Mm=\alpha_0\,\mathbb E\big[g_{\rm out}\eta^\T\big],\qquad
q-\Mm\Mm^\T=\alpha_0\,V\,\mathbb E\big[g_{\rm out}g_{\rm out}^\T\big]\,V.
\label{T:eq:sp}
\end{equation}
These saddle-point equations for the alignment of the student can be interpreted as follows: the thermal covariance $V$ is the prior covariance $\Lambda^{-1}$ reduced by the stiffness of the data; the overlap with the teacher is the prior covariance times the correlation of the force with the teacher indices; and finally the deterministic overlap of the weights orthogonal to the teacher is driven by the second moment of the force.

In terms of the conjugates of the standard derivation, $\hat\Mm=\alpha_0\,\partial_\Mm G_E$, $\hat V=-\alpha_0\mathbb E\,\partial_\omega g_{\rm out}$ and $\hat q=\alpha_0\mathbb E[g_{\rm out}g_{\rm out}^\T]$, the same equations read
\begin{equation}
V=(\Lambda+\hat V)^{-1},\qquad \Mm =V\hat \Mm ,\qquad q=\Mm\Mm^\T+V\hat qV.
\label{T:eq:sp_hat}
\end{equation}
Note that the inner saddle-point equations \eqref{T:eq:sp} and \eqref{T:eq:sp_hat} depend through the linear unit at index position $0$ on the bulk statistics, for which we get the additional outer saddle-point equations below.

\paragraph{Stationarity in the bulk, readouts and offset.} 
Let $F(\mathbf h)=\sum_{a=1}^mc_a\sigma(h_a)+s_Qh_0+b_0$ be the mean of $P_{\rm out}$. Stationarity of $\Phi_m$ in the remaining order parameters $(Q,c,b_0)$ gives
\begin{align}
r\lambda_1c_a & =\frac{\alpha_0}{T_Q}\,\mathbb E\E{(y-F)\,\sigma(h_a)},\qquad a=1,\dots,m,\label{T:eq:sp_c}\\
0 & =\mathbb E\E{y-F},\label{T:eq:sp_b}\\
Q & =1+\frac1r\big(\Rm_{00}-1\big)+\frac{\alpha_0}{r}\,\frac{Q\kappa_*}{\lambda_1T_Q^2}\,\mathbb E\E{(y-F)^2-T_Q}.\label{T:eq:sp_Q}
\end{align}
We note that Eq.~\eqref{T:eq:sp_c} is a delta rule; the readout of a condensed unit is the correlation of its activity with the residual that the bulk and the other units leave on the training set. Eq.~\eqref{T:eq:sp_b} fixes the offset $b_0$ when $\kappa_0\neq0$. Eq.~\eqref{T:eq:sp_Q} corresponds to Eq.~\eqref{S:eq:saddle}: $Q$ grows when the data stretch the linear unit beyond its prior norm ($\Rm_{00}>1$) and when the training residual exceeds the noise level $T_Q$.

\paragraph{Reduced inner integral.}
As $P_{\rm out}$ is Gaussian in the coordinate $h_0$ of the effective linear bulk, this direction can be integrated exactly. Write $\tilde{\mathbf h}=(h_1,\dots,h_m)$, split $\omega$ and $V$ into the blocks of the linear and of the condensed indices, $\omega=(\omega_0,\tilde\omega)$ and $V=\begin{psmallmatrix}V_{00}&\tilde V_0^\T\\\tilde V_0&\tilde V\end{psmallmatrix}$, and set $\beta=\tilde V^{-1}\tilde V_0$ and $V_{0|}=V_{00}-\tilde V_0^\T\tilde V^{-1}\tilde V_0$; then
\begin{equation}
Z_{\rm out}=\int_{\R^m}d\tilde{\mathbf h}\;\N(\tilde{\mathbf h};\tilde\omega,\tilde V)\;\N\Big(y;\ \sum_ac_a\sigma(h_a)+s_Q\big(\omega_0+\beta^\T(\tilde{\mathbf h}-\tilde\omega)\big)+b_0,\ T_Q+s_Q^2V_{0|}\Big).
\label{T:eq:inner}
\end{equation}
The inner integral is thus $m$-dimensional and independent of the number $k$ of teacher directions. The outer average over $(\eta,\zeta)$ has $k+m+1$ dimensions.

\subsection{The KR sector in closed form}
For $m=0$ the effective model is linear, $P_{\rm out}=\N(y;s_Qh_0+b_0,T_Q)$, and Eq.~\eqref{T:eq:sp} is solved in closed form. The teacher enters only through three numbers, written as averages over $\eta\sim\N(0,\one_k)$: the mean $\bar g=\mathbb E\,g(\eta)$, its variance $v_g=\mathrm{Var}[g(\eta)]$ and the norm $g_1$ of the vector $\mathbb E[g(\eta)\,\eta]\in\R^k$ of its first Hermite coefficients. Writing $D= T_Q+s_Q^2V$, the offset is $b_0=\bar g$, the overlap $\Mm\in\R^{1\times k}$ is parallel to $\mathbb E[g\,\eta]$ with norm $M$, and
\begin{equation}
\begin{gathered}
V=\frac{-B+\sqrt{B^2+4s_Q^2T_Q}}{2s_Q^2},\qquad B=T_Q+(\alpha_0-1)s_Q^2,\qquad
M=\frac{\alpha_0s_QV}{D}\,g_1,\\
q=\frac{M^2+\chi\,(v_g-2s_QMg_1)}{1-\chi s_Q^2},\qquad \chi=\frac{\alpha_0s_Q^2V^2}{D^2}.
\end{gathered}
\label{T:eq:kr}
\end{equation}
For $\kappa_0=0$ there is no offset and $v_g$ is replaced by $\mathbb E\,g^2$. The remaining saddle point in $Q$ then maximizes $\Phi_0=\frac r2(\log Q-Q+1)+G_S+\alpha_0G_E$ with $G_E=-\frac12\log(2\pi D)-(v_g-2s_QMg_1+s_Q^2q)/2D$, and the test loss in Eq.~\eqref{T:eq:testloss} is
\begin{equation}
\varepsilon_{\rm KR}=v_g-2s_QMg_1+s_Q^2(q+V)+\frac{Q\kappa_*}{\lambda_1}\ \xrightarrow[\ \alpha_0\to\infty\ ]{}\ v_g-g_1^2+\frac{Q\kappa_*}{\lambda_1}.
\label{T:eq:krloss}
\end{equation}
\paragraph{Remarks.}
(i) The bulk learns the linear part of the teacher, the function $\mathbb E[g\,\eta]\cdot\eta$, as kernel and random-feature regression do in the proportional regime~\cite{ghorbani,mei_rf,hu_lu,cui}, while the nonlinear part of variance $v_g-g_1^2$ acts as noise. (ii) Teachers with the same $\bar g$, $v_g$ and $g_1$ are indistinguishable for KR, independent of the number of directions $k$: e.g. for the two-index teacher of the main text the bulk learns the single direction $\eta_1+\gamma\eta_2$. (iii) As $q\geq M^2$, $\varepsilon_{\rm KR}\geq v_g-g_1^2$, and the wide network can go below this value only by condensation. (iv) For $m=0$ the effective model is Gaussian and replica symmetry is exact: the same $\Phi_0$ follows without replicas from the KR action, Eq.~(2) of the main text, and the Marchenko--Pastur law~\cite{marchenko_pastur} for $A=T_Q\one+s_Q^2XX^\T/N_0$, whose resolvent $t=\lim\frac1P\mathrm{Tr}A^{-1}$ is related to the solution above by $V=1/(1+\alpha_0s_Q^2t)$ and $D=1/t$.

\subsection{Branches, symmetries and observables}
\paragraph{Sector branches.} Letting $c_a\to0$ in the sector $m$ decouples unit $a$ and its weights return to the bulk, such that $\Phi_m(c_a=0)=\Phi_{m-1}$. The maximum over $c$ in Eq.~\eqref{T:eq:Phi} thus always contains the lower sectors as local maxima. We denote as $\Phi_m$ only a branch of solutions with all $c_a\neq0$. Such a branch exists above a spinodal point; it is metastable where $\Phi_m<\Phi_{m-1}$, and the equilibrium sector changes where two branches cross to $\Phi_m>\Phi_{m-1}$.

\paragraph{Local stability.} In this model, every branch is locally stable against the condensation of a further unit. A unit with readout $c\sqrt N$ acts up to second order in $c$ as a part $\lambda_1c^2$ of the bulk renormalization shifted onto a single unit: this does not improve the fit but has an entropy cost for the bulk readouts, so that $\Phi_{m+1}(c)-\Phi_m=-r\lambda_1c^2/(2Q)+O(c^3)$. This is the curvature of the local maxima at $c_a=0$ noted above. Here $\Phi_{m+1}(c)$ is the stationary point in all other variables than $c$, so the expansion includes the simultaneous optimal growth of overlap with the teacher. A condensed $m+1$ branch therefore does not bifurcate continuously from the lower sector. Instead it can appear only in a first-order transition at a finite readout and overlap. The argument in this form rests on the equivalence of all bulk units, which holds for one hidden layer without biases and isotropic inputs.

\paragraph{Branch symmetries.}
$\Phi_m$ is invariant under permutations of the condensed units. For odd $\sigma$ it is also invariant under $(w_a,c_a)\to(-w_a,-c_a)$. If $g$ is invariant under an orthogonal map $O$ of $\R^k$, for instance a permutation of the indices of a symmetric teacher, $\Phi_m$ is also invariant under $\Mm\to\Mm O^\T$.

\paragraph{Observables.}
For a fresh input, a single replica has $(\eta,\mathbf h)\sim\N\Big(0,\begin{psmallmatrix}\one_k&\Mm ^\T\\\Mm &\Rm \end{psmallmatrix}\Big)$, $\Rm =q+V$. The Bayesian test loss is
\begin{equation}
\varepsilon=\mathbb E\Big[\big(g(\eta)-F(\mathbf h)\big)^2\Big]+\frac{Q\kappa_*}{\lambda_1},\qquad F(\mathbf h)=\sum_{a=1}^mc_a\sigma(h_a)+s_Qh_0+b_0,
\label{T:eq:testloss}
\end{equation}
where the last term is the variance of the nonlinear part of the bulk at a new input, and we note that Eq.~\eqref{T:eq:sp_b} fixes the mean residual to zero on the training set but not on a test point. Computing the test loss needs only pairwise Gaussian expectations: $\mathbb{E}\sigma(h_a)\sigma(h_b)$, $\mathbb{E} g(\eta)\sigma(h_a)$,  and Stein's identity~\cite{stein} for the linear terms. The condensed units' alignments are the rows of $\Mm $, normalized by $\sqrt{\Rm _{aa}}$, so the cosine of unit $a$ with teacher direction $j$ is $\Mm_{aj}/\sqrt{\Rm_{aa}}$.
\paragraph{Replica symmetry.} Log-concavity of the Gibbs measure can provide a sufficient mechanism for the concentration of the overlaps and thereby for replica symmetry~\cite{barbier_rs,camilli26a}. This mechanism is not generally available in the effective model of the condensate: for $m\geq1$ the nonlinearity $\sigma$ enters the mean of $P_{\rm out}$ in Eq.~\eqref{T:eq:A_Z}, and the posterior of the weights is not generally log-concave. Recent hierarchical free-energy bounds for nonconvex perceptron models~\cite{camilli26b} may provide a starting point for investigating to what extent replica symmetry breaking can appear in this regime. Nonetheless, the agreement with posterior sampling on both sides of the transitions largely supports the validity of the replica-symmetric solution in the settings studied here.

\subsection{Numerical implementation of the saddle-point equations}\label{sec:sm:numdetails}

\paragraph{Energetic term.} For each sector $m$ we solve Eqs.~\eqref{T:eq:sp}, \eqref{T:eq:sp_c}--\eqref{T:eq:sp_Q}. All averages in them are built from the reduced inner integral Eq.~\eqref{T:eq:inner}, which is an $m$-dimensional integral over $\tilde{\mathbf h}$. For $m=0$ no integral is left. \textbf{Erf.} For $m=1,2$ we compute it numerically. We write $\tilde{\mathbf h}=\tilde\omega+\tilde V^{1/2}\mathbf z$, with $\tilde V^{1/2}$ the Cholesky factor of $\tilde V$ and $\mathbf z\sim\N(0,\one_m)$, and use the trapezoidal rule on a regular grid in $\mathbf z$, keeping the points with $|\mathbf z|\le z_{\rm max}$. \textbf{ReLU.} For $m=1$, Eq.~\eqref{T:eq:inner} is exact: $\sigma(h_1)$ is linear on each side of $h_1=0$, so the integrand is Gaussian on each side and the two sides give Gaussian evidences times truncated-normal moments. The vector $g_{\rm out}$ and the matrix $\partial_\omega g_{\rm out}$ of Eq.~\eqref{T:eq:gout} are first and second moments of $\tilde{\mathbf h}$ under the same integrand, so Eqs.~\eqref{T:eq:dGE} and \eqref{T:eq:sp_hat} need no numerical differentiation.

\paragraph{Outer average.} After the inner integral, $G_E$ and every quantity that enters the saddle-point equations is an average $\mathbb E_{\eta,\zeta}F(\eta,\omega)$, Eqs.~\eqref{T:eq:GE} and \eqref{T:eq:dGE}. We do not sample $\eta$ and $\zeta$, but integrate by quadrature over the Gaussian vector $(\eta,\tilde\omega,\omega_0)\in\R^{k+m+1}$, with $\omega=\Mm\eta+(q-\Mm\Mm^\T)^{1/2}\zeta$. For the teacher variables $\eta$ we use Gauss--Legendre quadrature for the ReLU teacher and the trapezoidal rule for erf, with the Gaussian density included in the weights; for the components of $\zeta$, which give $\tilde\omega$ and $\omega_0$, we use Gauss--Hermite quadrature.

\paragraph{Fixed-point iteration.} The solution is found as a fixed point: starting from the current values of $(Q,c,b_0,\Mm,q,V)$ we (1) update $V,\Mm,q$ with Eq.~\eqref{T:eq:sp_hat}; (2) update $(c,b_0)$ by one step of regularized least squares on the condensed features, with the posterior held fixed, whose fixed point is Eqs.~\eqref{T:eq:sp_c}--\eqref{T:eq:sp_b}; (3) move $\log Q$ by a clipped gradient step whose stationary point is Eq.~\eqref{T:eq:sp_Q}. The iteration is damped, then accelerated with Anderson mixing, and stopped when the largest change of any variable is below $10^{-9}$. Only stationarity is imposed; we did not compute the curvature of $\Phi_m$ at the solutions.

\paragraph{Branches and transitions.} The saddle-point equations can have several solutions at the same load, so we follow each sector $m$ as a separate branch on a grid of loads. The branch with $m=0$ is followed upwards from the smallest load, each load starting from the solution at the previous one. A condensed branch, $m\ge1$, is started at the largest load from one or a few initial points, in which each condensed unit has a large overlap with a chosen teacher direction (or combination of directions) and a chosen readout; among the converged solutions in which every condensed unit stands out of the bulk we keep the one with the largest $\Phi_m$. A bulk readout $v$ has posterior second moment $\E{v^2}=Q/\lambda_1$, and a condensed one is $v_a=c_a\sqrt N$, so we require it to exceed three standard deviations, $|c_a|>3\sqrt{Q/(\lambda_1N)}$. We then follow it downwards, starting each load from the linear extrapolation of the two previous ones, until the iteration no longer converges to a solution of this kind, and refine the lowest load reached by bisection, which is an upper bound on the spinodal of the branch.

\begin{figure}\centering
\includegraphics[width=\linewidth]{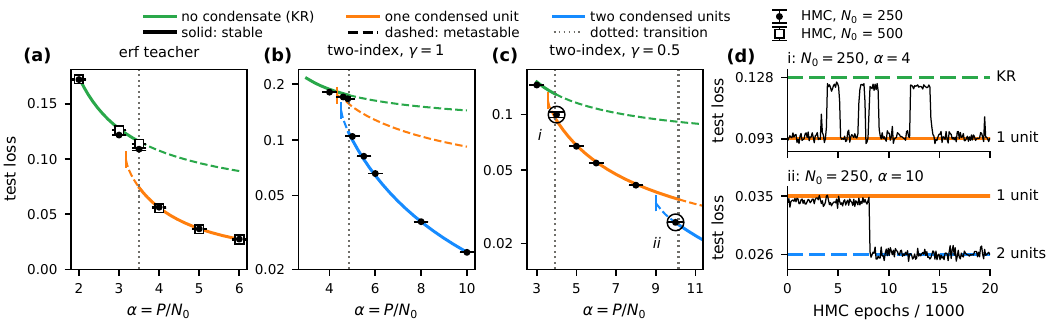}
\caption{\textbf{Condensation transitions for further teachers, and HMC histories.}
Same setting as in Fig.~3 of the main text.
(a) Single-index teacher $y=\mathrm{erf}(\Theta_1^\T x)$ and erf student.
(b) Two-index teacher $y=\mathrm{erf}(\Theta_1^\T x)+\gamma\,\mathrm{erf}(\Theta_2^\T x)$ with $\gamma=1$, erf student. Here the stable branch goes directly from zero to two condensed units.
(c) Panel (b) of Fig.~3 of the main text (two-index teacher with $\gamma=0.5$), shown up to $\alpha\simeq11$.
(d) HMC histories of the test loss for the two runs circled in (c). Horizontal lines are the theory values at that load (solid: stable; dashed: metastable).
HMC estimates (markers) against replica theory for KR (green line, zero condensed units), and one (orange) and two condensed units (blue). Solid, dashed and dotted lines as in Fig.~3 of the main text.
Error bars are within the markers.}
\label{S:fig:numerics}
\end{figure}

A transition is the load at which the sector with the largest free entropy changes. For two sectors $m<m'$ we evaluate $\Delta\Phi(\alpha_0)=\Phi_{m'}(\alpha_0)-\Phi_m(\alpha_0)$ at the loads where both branches exist, and take two consecutive ones between which it changes sign. We then find the zero of $\Delta\Phi$ between them with Brent's method. Each new load requires solving the saddle-point equations of both sectors, starting from the nearest point of the branch. The tolerance is $2\times10^{-3}$ in $\alpha_0$; a tolerance of $10^{-4}$ moves the transitions reported in the main text by less than $3\times10^{-4}$. The ReLU student is implemented for $m\le1$ only.
For $\gamma=1$ (Fig.~\ref{S:fig:numerics}) the two features are equivalent and the branch $m=1$ is never stable: the crossings $m=1\to2$, $0\to2$ and $0\to1$ lie at $4.834$, $4.836$ and $4.843$.

\end{document}